\documentclass[11pt]{article}
\usepackage[margin=1in]{geometry}
\usepackage{amsmath,amssymb,amsthm,mathtools,bm}
\usepackage[numbers,sort&compress]{natbib}   
\usepackage{graphicx,booktabs,multirow}
\usepackage{subcaption}
\usepackage[colorlinks=true,citecolor=blue,linkcolor=blue,urlcolor=blue]{hyperref}

\newtheorem{proposition}{Proposition}
\newtheorem{lemma}{Lemma}
\theoremstyle{definition}

\theoremstyle{remark}
\newtheorem{remark}{Remark}

\usepackage{algorithm}
\usepackage{algpseudocode}
\usepackage{float}

\numberwithin{equation}{section}

\theoremstyle{definition}
\newtheorem{assumption}{Assumption}
\theoremstyle{plain}

\title{Learning Sparse Covariate Adjustments \\ for Fast and Interpretable Multiple Testing}
\author{SongEun Kim \qquad Junyong Park$^\dagger$\\[0.4em]
  {\normalsize Department of Statistics, Seoul National University}}
\date{December 2026}

\begin{document}
\maketitle


\begin{abstract}
Covariates such as genomic annotations or molecular descriptors can improve multiple testing, but with many candidates it is often unclear which covariates shape the rejection rule, and iterative threshold learning is computationally demanding. We introduce SERA (Sparse Evidence Ranking and Adjustment), which writes the evidence for each hypothesis as a reference function of its $p$-value plus a sparse covariate adjustment. SERA learns this adjustment once from folded $p$-values and calibrates the resulting fixed ordering with Selective SeqStep+, which controls the false discovery rate in finite samples without refitting or sample splitting. The selected covariates enter the final rule directly, and their coefficients describe how each covariate changes the evidence relative to the $p$-value alone. In simulations with 100 candidate covariates, SERA recovers the informative covariates and attains power comparable to or higher than existing methods while controlling the false discovery rate. Its gains are largest when signals are sparse or hypotheses are fewer, and it requires a fraction of the computation time of AdaPT with refitting.
\end{abstract}


\section{Introduction}
\label{sec:introduction}

Large-scale studies increasingly pair each hypothesis with side information, such as genomic annotations, gene-level measurements, or molecular descriptors. These covariates can help prioritize hypotheses, but applications may provide many candidate features, only some of which are informative. A useful covariate-adaptive procedure should therefore use side information effectively and make clear how the retained covariates contribute to the final testing rule.

Existing methods incorporate covariates through different approaches. FDR regression models covariate-dependent signal prevalence, while AdaPT and AdaFDR learn covariate-dependent rejection thresholds under FDR control~\citep{scott2015fdrreg,lei2018adapt,zhang2019adafdr}. Regularization and model selection can support high-dimensional fitting, and sequential threshold updating offers flexibility, although repeated fitting can add computational cost. A complementary goal is to express a sparse set of covariate contributions directly in the evidence score that determines the final ordering, while keeping calibration of that ordering explicit.

We propose SERA (Sparse Evidence Ranking and Adjustment), which decomposes covariate-adaptive evidence into a common reference component, $\mathcal E_0(p)$, and a covariate adjustment, $\Delta(p,x)$. It estimates the reference and sparse adjustment using folded $p$-values, selects a covariate support, and fixes the resulting score before using the lower-versus-mirror directions for calibration. This separation makes the selected covariate effects directly readable from the learned score and avoids sequentially updating the score during calibration. Under certain assumptions, stated in Section~\ref{sec3_fdr_control}, the resulting procedure controls the FDR.


\begin{algorithm}[t]
\caption{SERA}
\label{alg:SERA}
\textbf{Input:} $p$-values $(P_i)_{i=1}^m$, covariates $(X_i)_{i=1}^m$, and target FDR level $\alpha$.\\
\textbf{Output:} rejection set $\widehat{\mathcal R}_\alpha$ and fitted score threshold.
\begin{algorithmic}[1]
\State Fold the $p$-values: $M_i\gets\min(P_i,1-P_i)$ for $i=1,\ldots,m$.
\State Fit and select a sparse adjustment $\widehat\Delta(p,x)$ using only $(M_i,X_i)_{i=1}^m$.
\State Compute $\widehat s_i=\log\{\widehat f(M_i\mid X_i)/\widehat f(1-M_i\mid X_i)\}$ and order hypotheses by decreasing $\widehat s_i$; let $\mathcal I_k$ denote the first $k$ hypotheses and $\mathcal K$ the endpoints of tied-score blocks.
\For{$k\in\mathcal K$}
    \State $R_k\gets\sum_{i\in\mathcal I_k}\mathbf 1\{P_i<1/2\}$; \quad $D_k\gets\sum_{i\in\mathcal I_k}\mathbf 1\{P_i\ge 1/2\}$.
\EndFor
\State $\widehat k_\alpha\gets\max\bigl(\{k\in\mathcal K:(1+D_k)/(R_k\vee1)\le\alpha\}\cup\{0\}\bigr)$.
\State Reject $\{H_i:i\in\mathcal I_{\widehat k_\alpha},\,P_i<1/2\}$.
\end{algorithmic}
\end{algorithm}



\section{Covariate-Adaptive Multiple Testing}
\label{sec2_covariate_adaptive}

For hypotheses indexed by $i=1,\ldots,m$, let $P_i\in(0,1)$ denote the p-value, let $X_i\in\mathcal X$ denote the associated covariates, and let $H_i\in\{0,1\}$ indicate whether hypothesis $i$ is null ($H_i=0$) or non-null ($H_i=1$). Write $\mathcal H_0=\{i:H_i=0\}$ for the set of true null hypotheses. For a rejection set $\widehat{\mathcal R}$, let $R=|\widehat{\mathcal R}|$ and $V=|\widehat{\mathcal R}\cap\mathcal H_0|$. The false discovery rate is
\begin{equation}
    \operatorname{FDR}
    =
    \mathbb E\!\left[\frac{V}{R\vee 1}\right].
    \label{eq:sec2_fdr}
\end{equation}
Covariate-adaptive multiple testing uses the auxiliary information $X_i$ to tailor the rejection rule across hypotheses while controlling this error rate.

A useful representation for describing several existing approaches is the conditional two-groups model. Let $\pi_1(x)$ be the conditional probability that a hypothesis is non-null, and let $f_1(\,\cdot\mid x)$ be the conditional density of its p-value under the alternative. Under this working representation,
\begin{equation}
\begin{aligned}
    H_i\mid X_i=x
    &\sim \operatorname{Bernoulli}\{\pi_1(x)\},\\
    P_i\mid H_i=0,X_i=x
    &\sim \operatorname{Uniform}(0,1),\\
    P_i\mid H_i=1,X_i=x
    &\sim f_1(\,\cdot\mid x),
\end{aligned}
\qquad
\pi_0(x)=1-\pi_1(x).
\label{eq:sec2_two_groups}
\end{equation}
The corresponding conditional mixture density is
\begin{equation}
    f(p\mid x)
    =
    \pi_0(x)+\pi_1(x)f_1(p\mid x).
    \label{eq:sec2_mixture}
\end{equation}
This representation provides a common language for the methods reviewed below, and Section~\ref{sec3_strength_evidence} uses it to define the evidence score. Section~\ref{sec3_fdr_control} states the conditions for our FDR guarantee.

\subsection{Related work}
\label{sec2_related_work}

The two-groups model leads to the local false discovery rate~\citep{Efron2001lfdr}, and its covariate-dependent version lets the prior probability of a signal vary with side information. FDR regression models $\pi_1(x)$ through a regression on covariates while sharing a common alternative density, and ranks hypotheses by the resulting local false discovery rate~\citep{scott2015fdrreg}. Independent hypothesis weighting (IHW) learns covariate-dependent weights for a weighted Benjamini--Hochberg procedure and obtains finite-sample FDR control through cross-weighting across folds of hypotheses~\citep{ihw2016,ignatiadis2021covariate}. Informative covariates in these applications include both domain annotations and quantities tied to statistical power, such as the mean normalized count of a gene in RNA-seq experiments~\citep{ihw2016,KorthauerEtAl2019}. The standard IHW implementation takes a single covariate per hypothesis. Because our applications involve many candidate covariates, we focus our comparisons on procedures that accept multivariate side information. Among these, AdaFDR fits a mixture of a generalized linear model and Gaussian components by EM and then optimizes the resulting covariate-dependent threshold for more discoveries~\citep{zhang2019adafdr}. Because this optimization is costly with many covariates, we use its fast variant, AdaFDR-Fast.

AdaPT learns a covariate-dependent threshold $s_t(x)$ through a sequence of shrinking rejection regions~\citep{lei2018adapt}. At step $t$, it counts the hypotheses in the candidate region and in its mirror image,
\begin{equation}
    R_t=\#\{i:P_i\le s_t(X_i)\},
    \qquad
    A_t=\#\{i:P_i\ge 1-s_t(X_i)\},
    \qquad
    \widehat{\operatorname{FDP}}_t=\frac{1+A_t}{R_t\vee 1}.
    \label{eq:sec2_adapt_fdp}
\end{equation}
The $p$-values inside either region are partially masked, so that the analyst observes only the pair $\{P_i,1-P_i\}$ together with the covariates. The remaining $p$-values are revealed. When $\widehat{\operatorname{FDP}}_t$ exceeds the target level, the threshold is shrunk, hypotheses leaving the regions are revealed, and the analyst may refit a working model, such as GLMs for $\pi_1(x)$ and the alternative strength, to choose the next threshold.

The design goal of AdaPT is interactivity. The next threshold may be any rule measurable with respect to the information revealed so far, so the analyst can change, tune, or overfit models at any iteration while retaining finite-sample FDR control~\citep{lei2018adapt}. Model refitting is the main computational cost of the procedure, and their implementation refits periodically along the threshold path. Regularized fits, such as $L_1$-penalized GLMs, may select different covariates in different model components and at different steps. Because each threshold is nested in the previous one, the final rejection region accumulates the restrictions imposed by every fit along the path, and the covariate dependence of the final rule reflects this sequence of models.

A related line of work tests hypotheses along a prespecified ordering, from most to least promising. ForwardStop, SeqStep, accumulation tests, and Adaptive SeqStep choose a stopping point along the ordering using cumulative functions of the $p$-values~\citep{gsell2016sequential,barber2015knockoffs,li2017accumulation,lei2016power}. Selective SeqStep+ uses one bit per hypothesis, whether its $p$-value falls below a cutoff, and rejects the hypotheses below the cutoff within the longest prefix whose estimated false discovery proportion is at most the target level~\citep{barber2015knockoffs}. Its guarantee requires the ordering to be fixed independently of the null bits, and the knockoff filter meets this requirement with a data-dependent ordering. AdaPT can incorporate a prior ordering by using the rank as a univariate covariate, so ordered testing can be viewed as a special case of covariate-adaptive testing~\citep{lei2018adapt}.

Two ideas from this literature guide our construction. Masking in AdaPT separates the magnitude of each $p$-value from its direction, so that a model can be fitted to the magnitudes while the directions remain available for calibration, and Lei and Fithian report that estimates based on masked data typically approach those based on the full data before the procedure stops. Selective SeqStep+ in turn calibrates one bit per hypothesis along an ordering that is fixed independently of those bits. Motivated by these two ideas, we construct a procedure for settings with many candidate covariates, where the goal is a single fitted rule whose covariate support is explicit. SERA learns a sparse covariate adjustment once from the folded $p$-values, fixes the resulting ordering, and calibrates it with Selective SeqStep+ using the directions. The selected covariates then determine the final rule, and the calibration requires no refitting. Section~\ref{sec3_strength_evidence} defines the evidence score that this adjustment modifies, and Section~\ref{sec3_fdr_control} shows that the fixed ordering yields finite-sample FDR control.

\section{Sparse Evidence Ranking}
\label{sec3_method}

\subsection{Strength of Evidence}
\label{sec3_strength_evidence}

A covariate should change the evidence assigned to a p-value only when it carries information about whether the hypothesis is non-null or about the alternative distribution of its p-value. We express this change relative to a common reference evidence. The conditional two-groups quantities from Section~\ref{sec2_covariate_adaptive} serve here as a working representation for defining the score. The assumptions used for FDR control are stated separately in Section~\ref{sec3_fdr_control}.

Under this working model, define the local false discovery rate as $\operatorname{lfdr}(p\mid x):=\Pr(H_i=0\mid P_i=p,X_i=x)$. Because the null p-value density is uniform, the corresponding non-null posterior log-odds are
\begin{equation}
\begin{aligned}
    \mathcal E(p,x)
    &:=
    \log\frac{1-\operatorname{lfdr}(p\mid x)}
              {\operatorname{lfdr}(p\mid x)}\\
    &=
    \operatorname{logit}\{\pi_1(x)\}
    +\log f_1(p\mid x).
\end{aligned}
\label{eq:sec3_evidence}
\end{equation}
Thus, $\mathcal E(p,x)$ combines the covariate-dependent prior odds of a signal with the evidence contributed by the p-value under the alternative.

Let $\pi_0\in(0,1)$ denote the marginal null proportion, so $1-\pi_0$ is the marginal non-null proportion. The reference alternative density $f_1(p)$ is the marginal of the conditional alternative density over the covariate distribution among non-null hypotheses:
\begin{equation}
    f_1(p)
    =
    \int f_1(p\mid x)\,dF_{X\mid H=1}(x).
    \label{eq:sec3_marginal_alternative}
\end{equation}
Thus, $f_1(p)$ is an alternative-conditional marginal density, not the marginal density of all p-values. Equivalently, by Bayes' rule, $1-\pi_0=\mathbb E_X\{\pi_1(X)\}$ and $f_1(p)=\mathbb E_X\{\pi_1(X)f_1(p\mid X)\}/(1-\pi_0)$, so $f_1$ averages the conditional alternative densities with weights proportional to the signal probability. The associated reference evidence and its covariate adjustment are
\begin{equation}
\begin{aligned}
    \mathcal E_0(p)
    &:=
    \operatorname{logit}(1-\pi_0)+\log f_1(p),\\
    \Delta(p,x)
    &:=
    \mathcal E(p,x)-\mathcal E_0(p)\\
    &=
    \operatorname{logit}\{\pi_1(x)\}
    -\operatorname{logit}(1-\pi_0)
    +\log\frac{f_1(p\mid x)}{f_1(p)}.
\end{aligned}
\label{eq:sec3_evidence_adjustment}
\end{equation}
Because the marginal density of all p-values is $f(p)=\pi_0+(1-\pi_0)f_1(p)$, the reference evidence is the posterior log-odds of a signal given the p-value alone, $\mathcal E_0(p)=\operatorname{logit}\Pr(H=1\mid P=p)$, and $\Delta(p,x)$ is the change in these log-odds from also observing $X=x$.

The first term in the adjustment captures how the covariate changes the prior odds of a signal relative to the reference. The second captures how it changes the alternative p-value evidence. If the covariate is uninformative in both components, its adjustment is zero. The decomposition therefore identifies the quantity to which Section~\ref{sec4_implementation} applies sparsity.

The decomposition \eqref{eq:sec3_evidence_adjustment} is an identity of the conditional two-groups representation, and it constrains the adjustment. Since $dF_{X\mid H=0}(x)=\pi_0(x)\,dF_X(x)/\pi_0$ and $e^{\mathcal E(p,x)}=\pi_1(x)f_1(p\mid x)/\pi_0(x)$,
\begin{equation}
    \mathbb E\!\left\{e^{\Delta(p,X)}\,\middle|\,H=0\right\}=1
    \qquad\text{for every }p\in(0,1).
    \label{eq:sec3_null_normalization}
\end{equation}
The exact adjustment is therefore a tilt of the posterior odds that averages to one over the covariate distribution of the null hypotheses. Motivated by this decomposition, Section~\ref{sec4_implementation} first estimates a $p$-value reference $\widehat{\mathcal E}_0$, fixes it, and learns a sparse adjustment $\Delta_{\widehat\theta}$ relative to it, giving the fitted evidence $\widehat{\mathcal E}=\widehat{\mathcal E}_0+\Delta_{\widehat\theta}$. The fixed reference anchors the adjustment. It is not required to coincide with the marginal of the final conditional model, and $\Delta_{\widehat\theta}$ is not required to satisfy \eqref{eq:sec3_null_normalization}. For interpretation, we use the marginal evidence $\widetilde{\mathcal E}_0$ implied by the fitted model itself, obtained by integrating the fitted conditional model over the empirical covariate distribution, together with the adjustment $\widetilde\Delta=\widehat{\mathcal E}-\widetilde{\mathcal E}_0$, which satisfies the empirical analogue of \eqref{eq:sec3_null_normalization}. Section~\ref{sec4_model_selection} gives their explicit forms. The quantity $\widetilde\Delta(p,x)$ measures how much knowing $x$, in addition to $p$, changes the fitted posterior log-odds of a signal. When two covariate values $x$ and $x'$ are compared at the same $p$-value, any $p$-only baseline cancels:
\begin{equation}
    \widehat{\mathcal E}(p,x)-\widehat{\mathcal E}(p,x')
    =
    \Delta_{\widehat\theta}(p,x)-\Delta_{\widehat\theta}(p,x')
    =
    \widetilde\Delta(p,x)-\widetilde\Delta(p,x'),
    \label{eq:sec3_relative_adjustment}
\end{equation}
so relative covariate contributions can be read directly from the fitted adjustment.

\subsection{FDR Control}
\label{sec3_fdr_control}

The decomposition \eqref{eq:sec3_evidence_adjustment} motivates learning a sparse covariate adjustment from folded $p$-values. The folded value $M_i$ retains the magnitude of the evidence and leaves the lower-versus-mirror direction for calibration. We fit the score once and fix its ordering. In the framework of \citet{lei2018adapt}, this corresponds to an analyst who commits to a single model before any direction is revealed, so calibration reduces to a fixed ordered list. As in the knockoff filter, where the ordering is computed without the signs that later supply the calibration bits~\citep{barber2015knockoffs}, the ordering here uses $(M_i,X_i)$ and the calibration uses the direction of $P_i$. Selective SeqStep+ calibrates such one-bit information along a fixed ordering~\citep{barber2015knockoffs}, and Theorem~1 of \citet{li2022multienvironment} extends its guarantee to bits that are conditionally valid given the ordering statistic and the other bits. Lemma~\ref{lem:sec3_direction_validity} shows that conditional mirror-conservatism and conditional independence supply this validity, so the guarantee holds for any working model used to construct the score.

Let $M_i=\min(P_i,1-P_i)$ denote the folded $p$-value, and let
$\mathcal M=\sigma\{(M_i,X_i):i=1,\ldots,m\}$ denote the information used to fit and select the evidence score. Any algorithmic randomization is independent of the $p$-values and may be included in $\mathcal M$. For a fitted conditional mixture density $f_{\widehat\theta}(p\mid x)$, define the score
\begin{equation}
    \widehat s(m,x)
    =
    \log\frac{f_{\widehat\theta}(m\mid x)}
              {f_{\widehat\theta}(1-m\mid x)}
    =
    \log\!\left\{1+
      e^{\widehat{\mathcal E}_0(m)+\Delta_{\widehat\theta}(m,x)}
    \right\}
    -
    \log\!\left\{1+
      e^{\widehat{\mathcal E}_0(1-m)+\Delta_{\widehat\theta}(1-m,x)}
    \right\}.
    \label{eq:sec3_side_score}
\end{equation}
The first expression is the fitted log odds that the observed $p$-value is the lower member of its masked pair, conditional on $M_i=m$ and $X_i=x$. The second follows from the induced mixture model in Section~\ref{sec4_sparse_adjustment}, whose normalization cancels in the density ratio. The score and its ordering are fixed using $\mathcal M$, before any directions are used. A covariate excluded from the fitted support contributes no direct term to $\Delta_{\widehat\theta}$ at either member of the pair.

\begin{assumption}[Conditional mirror-conservatism and null independence]
\label{ass:sec3_conditional_mirror}
Conditionally on the covariate vector $\mathbf X$ and the non-null $p$-values $\mathbf P_{\mathcal H_1}$, the null $p$-values are mutually independent. For every $i\in\mathcal H_0$ and every interval $[a_1,a_2]\subset[0,1/2)$,
\begin{equation}
    \Pr\!\left(P_i\in[a_1,a_2]\mid
        \mathbf X,\mathbf P_{\mathcal H_1}\right)
    \le
    \Pr\!\left(P_i\in[1-a_2,1-a_1]\mid
        \mathbf X,\mathbf P_{\mathcal H_1}\right).
    \label{eq:sec3_mirror_conservative}
\end{equation}
Throughout, $\mathcal H_0$ is treated as fixed. Under the two-groups representation \eqref{eq:sec2_two_groups}, the statements hold conditionally on $(H_1,\ldots,H_m)$.
\end{assumption}

The procedure orders hypotheses by decreasing fitted score. Let
$i_{(1)},\ldots,i_{(m)}$ denote this ordering and
$\mathcal I_k=\{i_{(1)},\ldots,i_{(k)}\}$. The ordering and tie handling use only $\mathcal M$, and $\mathcal K$ contains the endpoints of tied-score blocks. Restricting the stopping index to $\mathcal K$ follows the original definition of Selective SeqStep+, in which the stopping index ranges over a prespecified subset of positions~\citep{barber2015knockoffs}. Here $\mathcal K$ is determined by $\mathcal M$. For each $k\in\mathcal K$, define the lower-side and mirror-side counts
\begin{equation}
    R_k
    =
    \sum_{i\in\mathcal I_k}\mathbf 1\{P_i<1/2\},
    \qquad
    D_k
    =
    \sum_{i\in\mathcal I_k}\mathbf 1\{P_i\ge 1/2\},
    \qquad
    \widehat{\operatorname{FDP}}_k^{+}
    =
    \frac{1+D_k}{R_k\vee1}.
    \label{eq:sec3_mirror_fdp}
\end{equation}
Values exactly equal to $1/2$ are counted on the mirror side and are not rejected. Selective SeqStep+ chooses the largest prefix whose mirror-count ratio is at most the target level:
\begin{equation}
    \widehat k_\alpha
    =
    \max\left(
      \left\{k\in\mathcal K:
        \widehat{\operatorname{FDP}}_k^{+}\le\alpha\right\}
      \cup\{0\}
    \right),
    \qquad
    \widehat{\mathcal R}_\alpha
    =
    \{i\in\mathcal I_{\widehat k_\alpha}:P_i<1/2\}.
    \label{eq:sec3_seqstep_rejections}
\end{equation}
We set $\mathcal I_0=\varnothing$.

\begin{lemma}[Conditional validity of the direction indicator]
\label{lem:sec3_direction_validity}
Under Assumption~\ref{ass:sec3_conditional_mirror}, define the auxiliary variable
\begin{equation}
    Q_i
    =
    \begin{cases}
      1/2,&P_i<1/2,\\
      1,&P_i\ge1/2.
    \end{cases}
    \label{eq:sec3_auxiliary_pvalue}
\end{equation}
For every $i\in\mathcal H_0$ and $t\in[0,1]$,
\begin{equation}
    \Pr\!\left(Q_i\le t\mid
      \mathbf M,\mathbf X,\mathbf P_{\mathcal H_1},
      \mathbf Q_{\mathcal H_0\setminus\{i\}}\right)
    \le t.
    \label{eq:sec3_conditional_superuniformity}
\end{equation}
Consequently, the same inequality holds conditional on the fitted score vector $\mathbf S=(\widehat s(M_i,X_i))_{i=1}^m$ and all other auxiliary variables $\mathbf Q_{-i}$.
\end{lemma}

\begin{proof}
Fix $i\in\mathcal H_0$ and condition first on $\mathbf X$ and $\mathbf P_{\mathcal H_1}$. For any magnitude interval $B\subset[0,1/2)$, Assumption~\ref{ass:sec3_conditional_mirror} gives
\[
\Pr(P_i<1/2,\ M_i\in B\mid\mathbf X,\mathbf P_{\mathcal H_1})
\le
\Pr(P_i>1/2,\ M_i\in B\mid\mathbf X,\mathbf P_{\mathcal H_1}).
\]
Thus, conditional on $M_i$ and these variables, the probability of the lower side is at most $1/2$, almost surely. Conditional independence of the null $p$-values preserves this bound after conditioning on the other null magnitudes and directions. If $M_i=1/2$, the definition assigns $Q_i=1$, so this case is conservative as well. Hence
$\Pr(Q_i=1/2\mid\mathbf M,\mathbf X,\mathbf P_{\mathcal H_1},
\mathbf Q_{\mathcal H_0\setminus\{i\}})\le1/2$.
Because $Q_i$ takes only the values $1/2$ and $1$, its conditional CDF is zero for $t<1/2$, at most $1/2$ for $1/2\le t<1$, and equal to one at $t=1$. This proves \eqref{eq:sec3_conditional_superuniformity}. The fitted score vector and $\mathbf Q_{-i}$ are measurable with respect to the conditioning information above, so the final claim follows by the tower property. This conditioning set, the ordering statistic together with the other auxiliary variables, is the one used in Theorem~1 of \citet{li2022multienvironment}.
\end{proof}

\begin{proposition}[Finite-sample FDR control]
\label{prop:sec3_fdr_control}
Suppose the fitted score and its ordering are measurable with respect to $\mathcal M$ and independent algorithmic randomization, and Assumption~\ref{ass:sec3_conditional_mirror} holds. Then the rejection set in \eqref{eq:sec3_seqstep_rejections}, obtained by applying Selective SeqStep+ at cutoff $1/2$, satisfies
\begin{equation}
    \operatorname{FDR}
    =
    \mathbb E\!\left[
      \frac{|\widehat{\mathcal R}_\alpha\cap\mathcal H_0|}
           {|\widehat{\mathcal R}_\alpha|\vee1}
    \right]
    \le\alpha.
    \label{eq:sec3_fdr_guarantee}
\end{equation}
\end{proposition}

\begin{proof}
By Lemma~\ref{lem:sec3_direction_validity}, each null auxiliary variable $Q_i$ satisfies $\Pr(Q_i\le t\mid\mathbf S,\mathbf Q_{-i})\le t$ for every $t\in[0,1]$. This is the condition of Theorem~1 of \citet{li2022multienvironment}, with the fitted score $\mathbf S$ as the ordering statistic and cutoff $c=1/2$. The proof of that theorem uses only this conditional validity, so it applies to any ordering measurable with respect to $\mathcal M$. With $c=1/2$, the threshold $(1-c)c^{-1}\alpha$ equals $\alpha$, and the resulting rule is exactly \eqref{eq:sec3_mirror_fdp}--\eqref{eq:sec3_seqstep_rejections}. The specification of the evidence model affects the ordering and hence power, while FDR validity follows from Assumption~\ref{ass:sec3_conditional_mirror}.
\end{proof}

\begin{remark}[Choice of ranking statistic]
\label{rem:sec3_ranking}
Under the fitted model, let $r_i=\Pr_{\widehat\theta}(P_i<1/2\mid M_i,X_i)$, so that $\widehat s(M_i,X_i)=\operatorname{logit} r_i$. Replacing the counts in \eqref{eq:sec3_mirror_fdp} by their conditional expectations, a set $\mathcal I$ is feasible when $\sum_{i\in\mathcal I}(1-r_i)\le\alpha\sum_{i\in\mathcal I}r_i$, and its expected number of lower-side hypotheses is $\sum_{i\in\mathcal I}r_i$. Exchanging a member of $\mathcal I$ for a hypothesis with larger $r_i$ increases this number and relaxes the constraint, so the largest feasible set is a top-$k$ set in the order of $\widehat s$. This heuristic motivates ranking by the side score. With $\pi_{0,\widehat\theta}(x)=1-\pi_{1,\widehat\theta}(x)$ and the fitted local false discovery rate $\widehat{\operatorname{lfdr}}(m\mid x)=\pi_{0,\widehat\theta}(x)/f_{\widehat\theta}(m\mid x)$, the side score satisfies
\[
e^{-\widehat s(m,x)}
=
\widehat{\operatorname{lfdr}}(m\mid x)
\left\{1+\frac{\pi_{1,\widehat\theta}(x)f_{1,\widehat\theta}(1-m\mid x)}{\pi_{0,\widehat\theta}(x)}\right\},
\]
so ranking by $\widehat s$ agrees with ranking by the fitted local false discovery rate when $\pi_{1,\widehat\theta}(x)f_{1,\widehat\theta}(1-m\mid x)$ is small relative to $\pi_{0,\widehat\theta}(x)$, and the side score additionally accounts for alternative mass at the mirror point.
\end{remark}

\section{Implementation}
\label{sec4_implementation}

This section describes a general implementation of the evidence score in \eqref{eq:sec3_evidence_adjustment}. We first fit a reference model to the marginal folded $p$-values, then estimate a sparse covariate adjustment from the conditional folded likelihood. The resulting score is selected and fixed before the directional calibration in Section~\ref{sec3_fdr_control}. The working families below are generic. Appendix~\ref{app_beta_family} gives the beta-family example used in our experiments, and Appendix~\ref{app_real_data} gives the covariate basis used for zero-inflated annotations in the real-data applications.

\subsection{Reference model}
\label{sec4_reference}

Let $\psi_0$ index a working reference family with null proportion $\pi_0(\psi_0)$ and alternative-conditional marginal density $f_1(p;\psi_0)$. The corresponding density of the folded $p$-value $M_i=\min(P_i,1-P_i)$ is
\begin{equation}
    q_0(u;\psi_0)
    =
    2\pi_0(\psi_0)
    +
    \{1-\pi_0(\psi_0)\}
    \left\{
        f_1(u;\psi_0)+f_1(1-u;\psi_0)
    \right\},
    \qquad 0\le u\le \frac12.
    \label{eq:sec4_reference_folded_density}
\end{equation}
We estimate the reference parameters by maximizing the folded log-likelihood:
\begin{equation}
    \widehat\psi_0
    \in
    \underset{\psi_0\in\Psi_0}{\arg\max}
    \sum_{i=1}^{m}\log q_0(M_i;\psi_0).
    \label{eq:sec4_reference_fit}
\end{equation}
This gives $\widehat\pi_0$ and $\widehat f_1(p)$, and hence the fitted reference evidence $\widehat{\mathcal E}_0(p)
    =
    \operatorname{logit}(1-\widehat\pi_0)
    +
    \log\widehat f_1(p)$. Any working family whose folded density \eqref{eq:sec4_reference_folded_density} can be evaluated in closed form or numerically may be used, and Appendix~\ref{app_beta_family} describes the beta family used in our experiments.

\subsection{Sparse covariate adjustment}
\label{sec4_sparse_adjustment}

We separate the covariate-only contribution from the $p$-dependent covariate contribution. As a default working form, we use
\begin{equation}
    \Delta_\theta(p,x)
    =
    g_\beta(x)
    +
    \{\kappa+k_\gamma(x)\}\log p,
    \label{eq:sec4_default_adjustment}
\end{equation}
where
\begin{equation}
    g_\beta(x)
    =
    d_0+\sum_{j=1}^{d}g_j(x_j;\beta_j),
    \qquad
    k_\gamma(x)
    =
    \sum_{j=1}^{d}k_j(x_j;\gamma_j).
    \label{eq:sec4_additive_components}
\end{equation}
Here $g_\beta(x)$ is the covariate contribution that does not vary with $p$, while $k_\gamma(x)\log p$ allows the covariate effect to vary with the observed $p$-value. The common coefficient $\kappa$ allows a shared $p$-dependent correction to the reference evidence. We use the log-linear interaction $k_\gamma(x)\log p$ as the default form.

To obtain a coherent conditional working density, define
\begin{equation}
    R_\theta(p,x)
    =
    \exp\!\left\{
        \widehat{\mathcal E}_0(p)+\Delta_\theta(p,x)
    \right\},
    \qquad
    A_\theta(x)
    =
    \int_0^1 R_\theta(p,x)\,dp.
    \label{eq:sec4_odds_normalization}
\end{equation}
The induced conditional mixture is
\begin{equation}
    \pi_{1,\theta}(x)
    =
    \frac{A_\theta(x)}{1+A_\theta(x)},
    \qquad
    f_{1,\theta}(p\mid x)
    =
    \frac{R_\theta(p,x)}{A_\theta(x)},
    \qquad
    f_\theta(p\mid x)
    =
    \frac{1+R_\theta(p,x)}{1+A_\theta(x)}.
    \label{eq:sec4_induced_conditional_model}
\end{equation}
Thus,
$\operatorname{logit}\{\pi_{1,\theta}(x)\}
+\log f_{1,\theta}(p\mid x)
=\widehat{\mathcal E}_0(p)+\Delta_\theta(p,x)$.
This conditional mixture is a working representation for fitting and score construction, and the FDR guarantee is established separately in Section~\ref{sec3_fdr_control}.

For $u\in[0,1/2]$, the induced folded density and its log-likelihood are
\begin{equation}
    q_\theta(u\mid x)
    =
    f_\theta(u\mid x)+f_\theta(1-u\mid x)
    =
    \frac{
        2+R_\theta(u,x)+R_\theta(1-u,x)
    }{
        1+A_\theta(x)
    },
    \qquad
    \ell_F(\theta)
    =
    \sum_{i=1}^{m}\log q_\theta(M_i\mid X_i).
    \label{eq:sec4_folded_likelihood}
\end{equation}
We fit the covariate adjustment by minimizing the negative folded log-likelihood with a covariate-group penalty:
\begin{equation}
    \widehat\theta_\lambda
    \in
    \underset{\theta\in\Theta}{\arg\min}
    \left\{
        -\frac{1}{m}\ell_F(\theta)
        +
        \lambda\sum_{j=1}^{d}w_j
        \left\|\theta_j\right\|_2
    \right\}.
    \label{eq:sec4_group_penalized_fit}
\end{equation}
Here $\theta_j=(\beta_j,\gamma_j)$ denotes the coefficient block for covariate $j$, and the intercepts $d_0$ and $\kappa$ are not penalized. The default implementation uses the group Lasso penalty~\citep{yuan2006group}, and an ordinary Lasso penalty can also be used. Grouping $(\beta_j,\gamma_j)$ makes the penalty act on covariates rather than on individual coefficients. A covariate therefore enters or leaves the score as a whole, the selected support is a set of covariates, and the decision to include a covariate pools its evidence from both the prior-odds term and the $p$-dependent term. Covariates that encode a researcher's prior knowledge, such as a prespecified ranking of the hypotheses, can be added to $x$ and kept in every candidate support. The parameter space $\Theta$ enforces the restrictions needed for a finite normalizer $A_\theta(x)$. The reference fit, regularization path, model selection, and any refitting use only $(M_i,X_i)$.

By \eqref{eq:sec3_relative_adjustment}, the coefficients can be read on the evidence scale at a fixed $p$-value. When covariate $j$ enters linearly, with $g_j(x_j;\beta_j)=\beta_jx_j$ and $k_j(x_j;\gamma_j)=\gamma_jx_j$, a unit increase in $x_j$ changes the fitted posterior log-odds at $p$ by
\begin{equation}
    \beta_j+\gamma_j\log p,
    \qquad\text{equivalently, it multiplies the posterior odds by } e^{\beta_j}p^{\gamma_j}.
    \label{eq:sec4_coefficient_effect}
\end{equation}
The coefficient $\beta_j$ shifts the prior odds uniformly in $p$, and $\gamma_j$ determines how this shift varies with $p$. Because $\log p<0$, a negative $\gamma_j$ means that larger values of $x_j$ strengthen the evidence carried by small $p$-values. When $\beta_j$ and $\gamma_j$ have opposite signs, the effect changes direction at $p^\ast=\exp(-\beta_j/\gamma_j)$. Appendix~\ref{app_score_sensitivity} relates these evidence-scale effects to changes in the side score \eqref{eq:sec3_side_score}.

\subsection{Model selection and score construction}
\label{sec4_model_selection}

The regularization path yields candidate covariate supports. We refit each candidate support using the folded likelihood and select the working specification by an information criterion. In the current implementation we use folded BIC~\citep{schwarz1978bic},
\begin{equation}
    \operatorname{BIC}_F(S)
    =
    -2\ell_F(\widetilde\theta_S)
    +
    d_S\log m,
    \qquad
    \widehat S
    \in
    \underset{S\in\mathcal S}{\arg\min}
    \operatorname{BIC}_F(S),
    \label{eq:sec4_folded_bic}
\end{equation}
where $\mathcal S$ is the candidate support collection, $\widetilde\theta_S$ is the folded-likelihood refit on support $S$, and $d_S$ is its number of free parameters. Other prespecified information criteria can be substituted. The same criterion compares working specifications of the adjustment, such as the covariate-only form with $k_\gamma\equiv0$, the default form \eqref{eq:sec4_default_adjustment}, and richer interactions $h(p,x)$. Each candidate is refitted on its support without the penalty, so the selected coefficients carry no shrinkage from the regularization path.

Write $\widehat\theta=\widetilde\theta_{\widehat S}$ for the selected fit. The fitted score $\widehat s(M_i,X_i)$ is then computed from \eqref{eq:sec3_side_score} and held fixed for the ordering and Selective SeqStep+ calibration in Section~\ref{sec3_fdr_control}.

For interpretation (Section~\ref{sec3_strength_evidence}), the marginal evidence implied by the fitted model and the corresponding adjustment are
\begin{equation}
\begin{aligned}
    \widetilde{\mathcal E}_0(p)
    &=
    \widehat{\mathcal E}_0(p)
    +\log\sum_{i=1}^m \omega_i\,e^{\Delta_{\widehat\theta}(p,X_i)},\\
    \widetilde\Delta(p,x)
    &=
    \Delta_{\widehat\theta}(p,x)
    -\log\sum_{i=1}^m \omega_i\,e^{\Delta_{\widehat\theta}(p,X_i)},
\end{aligned}
\qquad
\omega_i=\frac{\pi_{0,\widehat\theta}(X_i)}{\sum_{l=1}^m\pi_{0,\widehat\theta}(X_l)},
\label{eq:sec4_fitted_marginal}
\end{equation}
where $\pi_{0,\widehat\theta}=1-\pi_{1,\widehat\theta}$. The first line is the logit of the fitted probability of a signal given $P=p$ alone, obtained by averaging \eqref{eq:sec4_induced_conditional_model} over $X_1,\ldots,X_m$, and the weights $\omega_i$ form the fitted covariate distribution of the null hypotheses. By construction, $\sum_i \omega_i e^{\widetilde\Delta(p,X_i)}=1$, the empirical analogue of \eqref{eq:sec3_null_normalization}. The correction term depends only on $p$, so these quantities leave the score, the ordering, and the rejections unchanged.

\section{Experiments}
\label{sec5_experiments}

\subsection{Simulation studies}
\label{sec5_simulation}

\begin{figure}[h!]
    \centering
    \includegraphics[width=\textwidth]{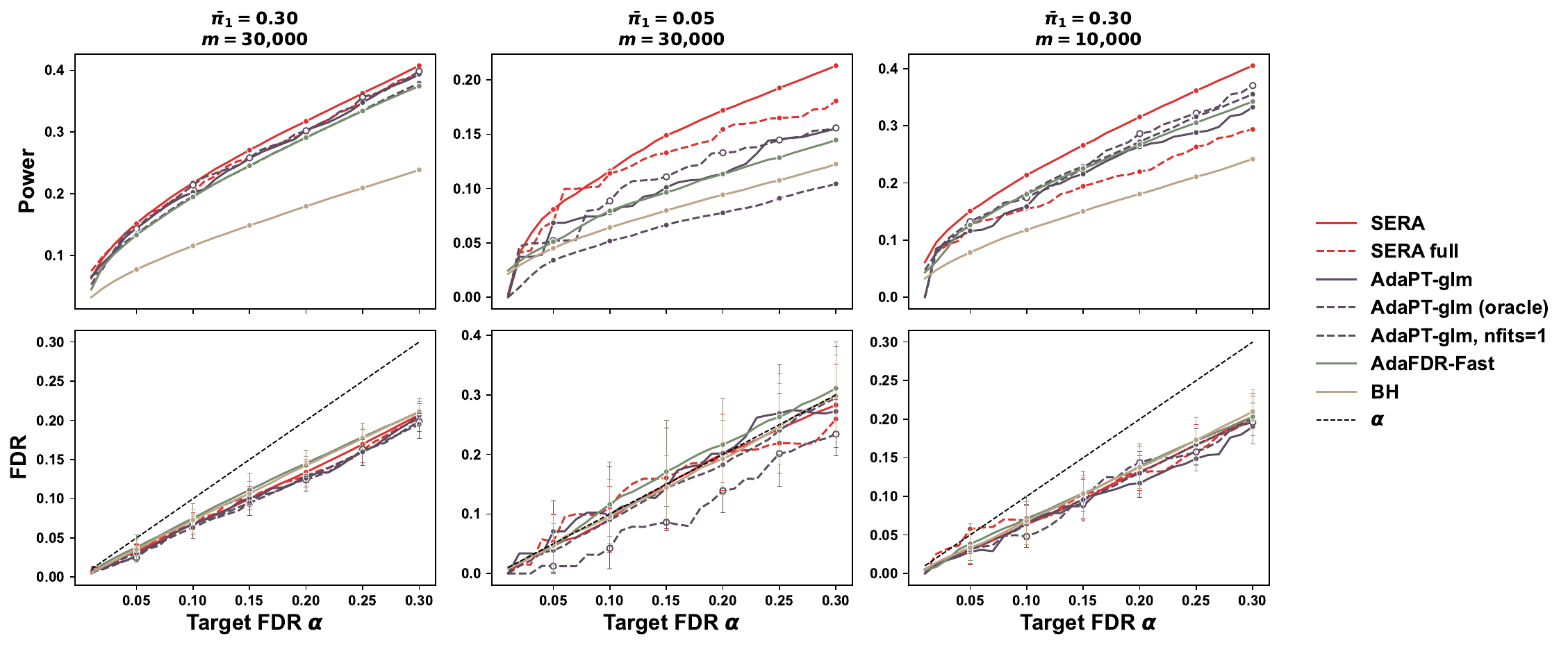}
    \caption{Power and FDR in the settings of Table~\ref{tab:sec5_sim_settings}.}
    \label{fig:sec5_sim_power}
\end{figure}

We follow the 100-dimensional example of \citet[Section~5.2]{lei2018adapt}. The covariates are $X_{ij}\sim\operatorname{Unif}(0,1)$ independently, $d=100$, and only $x_1$ and $x_2$ affect the signal probability and strength:
\begin{equation}
    \operatorname{logit}\{\pi_1(x)\}=\gamma_0+3x_1+3x_2,
    \qquad
    f_1(p\mid x)=\frac{1}{\mu(x)}\,p^{1/\mu(x)-1},
    \qquad
    \mu(x)=\max\{2x_1+2x_2,\,1\},
    \label{eq:sec5_sim_model}
\end{equation}
where $\gamma_0$ sets the average signal probability $\bar\pi_1$. Table~\ref{tab:sec5_sim_settings} lists the three settings. Figure~\ref{fig:sec5_sim_power} also shows two reference variants. SERA-full fits the adjustment on all $100$ covariates without the group lasso, and AdaPT-glm (oracle) fits AdaPT-glm on the two signal covariates alone.

\begin{table}[h!]
    \centering
    \caption{Simulation settings.}
    \label{tab:sec5_sim_settings}
    \begin{tabular}{cccccc}
        \toprule
        \multicolumn{2}{c}{S1} & \multicolumn{2}{c}{S2} & \multicolumn{2}{c}{S3} \\
        \cmidrule(lr){1-2}\cmidrule(lr){3-4}\cmidrule(lr){5-6}
        $\bar\pi_1$ & $m$ & $\bar\pi_1$ & $m$ & $\bar\pi_1$ & $m$ \\
        \midrule
        0.30 & 30{,}000 & 0.05 & 30{,}000 & 0.30 & 10{,}000 \\
        \bottomrule
    \end{tabular}
\end{table}

All methods control the FDR (Figure~\ref{fig:sec5_sim_power}). SERA attains the highest power in all three settings, above AdaPT-glm (oracle) as well. The gain is small with abundant signals (S1) and largest with sparse signals (S2) or fewer hypotheses (S3).

\begin{figure}[h!]
    \centering
    \includegraphics[width=0.8\textwidth]{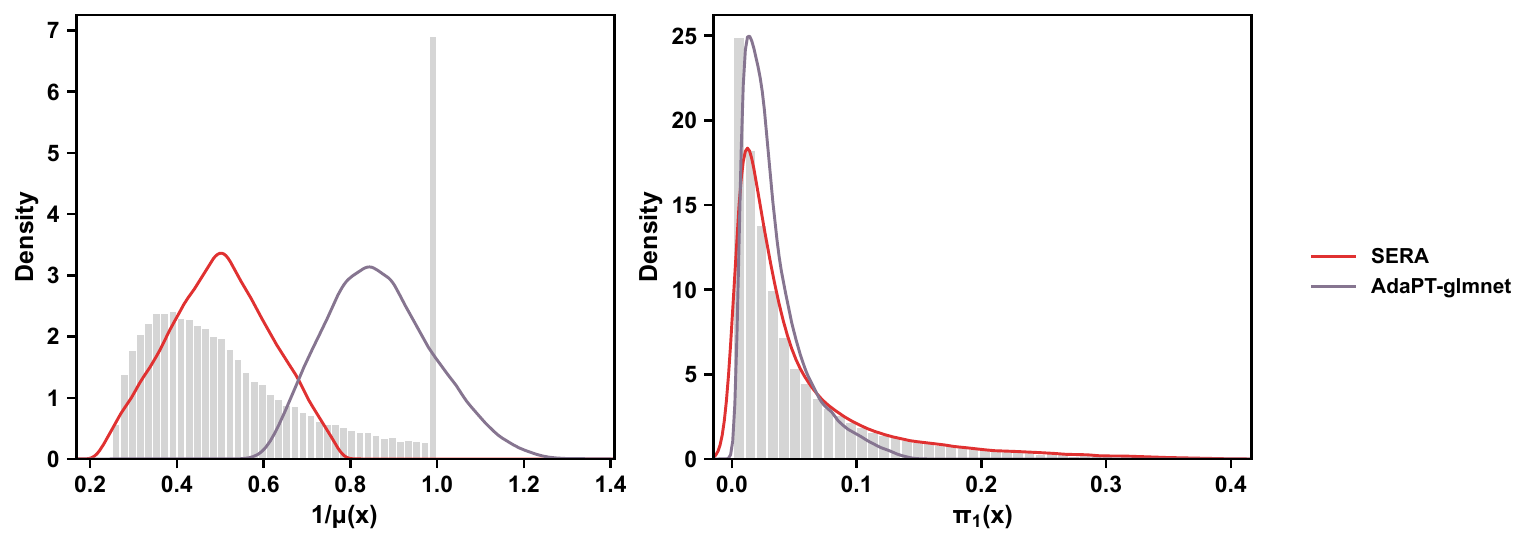}
    \caption{Fitted alternative shape and signal probability in S2. Shaded areas show the true values.}
    \label{fig:sec5_sim_mechanism}
\end{figure}

\paragraph{Learning evidence from a single fit.}
Both signal covariates raise the signal probability and strength. In S2, SERA recovers the spread of both quantities across hypotheses, whereas AdaPT-glmnet compresses it (Figure~\ref{fig:sec5_sim_mechanism}). A compressed fit assigns too little evidence to hypotheses in regions where signals are moderately frequent, and because AdaPT thresholds only shrink, the resulting restrictions persist in the final rule. With sparse signals, rejections rest on a few very small $p$-values, so the allocation of evidence across covariate values drives power. With abundant signals, most small $p$-values are non-null regardless, and the methods differ less. SERA estimates this structure in one fit, whereas AdaPT updates it through repeated refits.

\paragraph{Reallocation relative to the $p$-only reference.}
The $p$-only procedure applies Selective SeqStep+ to the ordering by $M_i$. We write $\widehat{\mathcal R}^{0}_\alpha$ for its rejection set and $\widehat{\mathcal R}_\alpha$ for that of a covariate-adaptive method. Table~\ref{tab:sec5_sim_reallocation} splits the rejections in S2 into the shared set $\widehat{\mathcal R}_\alpha\cap\widehat{\mathcal R}^{0}_\alpha$, the added set $\widehat{\mathcal R}^{+}_\alpha=\widehat{\mathcal R}_\alpha\setminus\widehat{\mathcal R}^{0}_\alpha$, and the removed set $\widehat{\mathcal R}^{-}_\alpha=\widehat{\mathcal R}^{0}_\alpha\setminus\widehat{\mathcal R}_\alpha$. SERA adds hypotheses at larger values of $x_1+x_2$, most of them non-null, and removes a small set at smaller values with a low proportion of signals. The AdaPT variants remove more hypotheses, most of which are non-null and lie at intermediate values of $x_1+x_2$. Relative to the $p$-only procedure, SERA gains $98$ true discoveries in this replication, compared with $39$ for AdaPT-glmnet and $-2$ for AdaPT-glm. The covariate adjustment of SERA therefore moves rejections toward regions where signals are frequent while retaining the signals that the $p$-value alone identifies.

\begin{table}[h!]
    \centering
    \small
    \caption{Rejections relative to the $p$-only procedure at $\alpha=0.10$ in S2 (seed 0).}
    \label{tab:sec5_sim_reallocation}
    \begin{tabular}{llccc}
        \toprule
        Method & Set & Size & Non-null proportion & Mean of $x_1+x_2$ \\
        \midrule
        \multirow{3}{*}{SERA}
            & $\widehat{\mathcal R}_\alpha\cap\widehat{\mathcal R}^{0}_\alpha$     & 123 & 0.927 & 1.532 \\
            & $\widehat{\mathcal R}^{+}_\alpha$ & 119 & 0.882 & 1.694 \\
            & $\widehat{\mathcal R}^{-}_\alpha$ & 18  & 0.389 & 0.854 \\
        \midrule
        \multirow{3}{*}{AdaPT-glm, 10 fits}
            & $\widehat{\mathcal R}_\alpha\cap\widehat{\mathcal R}^{0}_\alpha$     & 78 & 0.949 & 1.630 \\
            & $\widehat{\mathcal R}^{+}_\alpha$ & 54 & 0.833 & 1.750 \\
            & $\widehat{\mathcal R}^{-}_\alpha$ & 63 & 0.746 & 1.218 \\
        \midrule
        \multirow{3}{*}{AdaPT-glmnet}
            & $\widehat{\mathcal R}_\alpha\cap\widehat{\mathcal R}^{0}_\alpha$     & 95 & 0.947 & 1.620 \\
            & $\widehat{\mathcal R}^{+}_\alpha$ & 82 & 0.854 & 1.744 \\
            & $\widehat{\mathcal R}^{-}_\alpha$ & 46 & 0.674 & 1.086 \\
        \bottomrule
    \end{tabular}
\end{table}

\paragraph{Covariate selection and computation.}
SERA selects both signal covariates in every replication and few noise covariates (Table~\ref{tab:sec5_sim_selection_time}). SERA runs several times faster than AdaPT-glm with ten refits, and FDR regression and AdaPT-glmnet take longer still.\footnote{Entries computed from a single seed in Tables~\ref{tab:sec5_sim_reallocation} and~\ref{tab:sec5_sim_selection_time}, including those for the AdaPT methods, will be replaced by averages over replications in a revised version.}

\begin{table}[h!]
    \centering
    \small
    \caption{Selected covariates and elapsed time in seconds. The selection entries give the proportion of seeds selecting both signal covariates, with the selection rate of noise covariates in parentheses. Unstarred times are means over 50 seeds, and starred times are from seed 0.}
    \label{tab:sec5_sim_selection_time}
    \begin{tabular}{lcccccc}
        \toprule
        & \multicolumn{3}{c}{Selected covariates}
        & \multicolumn{3}{c}{Time (s)} \\
        \cmidrule(lr){2-4}\cmidrule(lr){5-7}
        Method & S1 & S2 & S3 & S1 & S2 & S3 \\
        \midrule
        SERA               & 1.00 (0.00) & 1.00 (0.04) & 1.00 (0.02) & 86.79 & 70.33 & 30.51 \\
        AdaPT-glmnet       & \multicolumn{3}{c}{not applicable} & -- & 1683.62$^{*}$ & -- \\
        \midrule
        AdaPT-glm, 10 fits & \multicolumn{3}{c}{all 100} & 458.93$^{*}$ & 480.69$^{*}$ & 147.82$^{*}$ \\
        FDR regression     & \multicolumn{3}{c}{all 100} & -- & 1492.20$^{*}$ & -- \\
        AdaFDR-Fast        & \multicolumn{3}{c}{all 100} & 7.72 & 8.05 & 8.28 \\
        \bottomrule
    \end{tabular}
\end{table}

\subsection{Real-data applications}
\label{sec5_real_data}

We apply SERA to variant-level association tests on chromosome~3 with functional annotations~\citep{finucane2015partitioning}, gene-level exome-wide association tests (ExWAS) for standing height~\citep{Backman2021}, gene-level CRISPR dependency tests comparing skin with other solid cancer cell lines~\citep{DepMap2024}, and compound-level concentration--response tests from the Tox21 p53 reporter assay with molecular descriptors~\citep{huang2016tox21}. Covariates that reflect statistical power, minor-allele frequency for chromosome~3 and coding-sequence length for ExWAS, are kept in every candidate support as prior covariates (Section~\ref{sec4_sparse_adjustment}). Appendix~\ref{app_real_data} describes the data and preprocessing.

\begin{figure}[h!]
    \centering
    \begin{subfigure}{\linewidth}
        \centering
        \includegraphics[width=\linewidth]{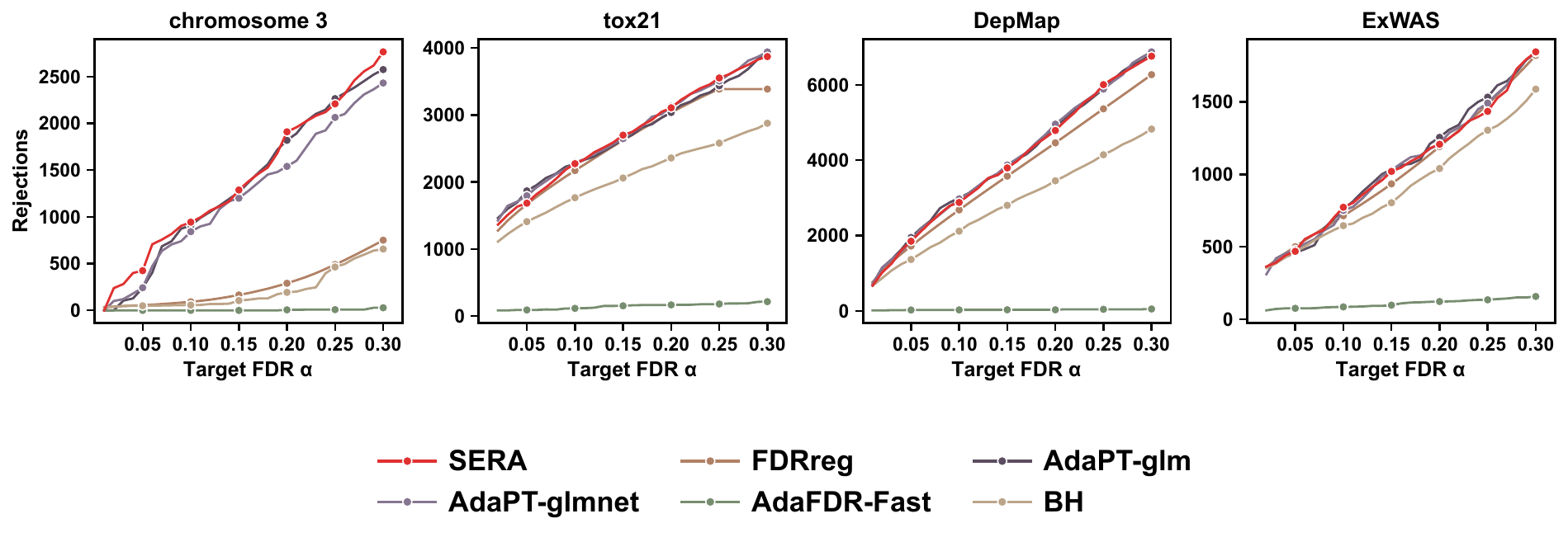}
        \caption{Number of rejections}
        \label{fig:sec5_real_count}
    \end{subfigure}

    \vspace{1em}

    \begin{subfigure}{\linewidth}
        \centering
        \includegraphics[width=\linewidth]{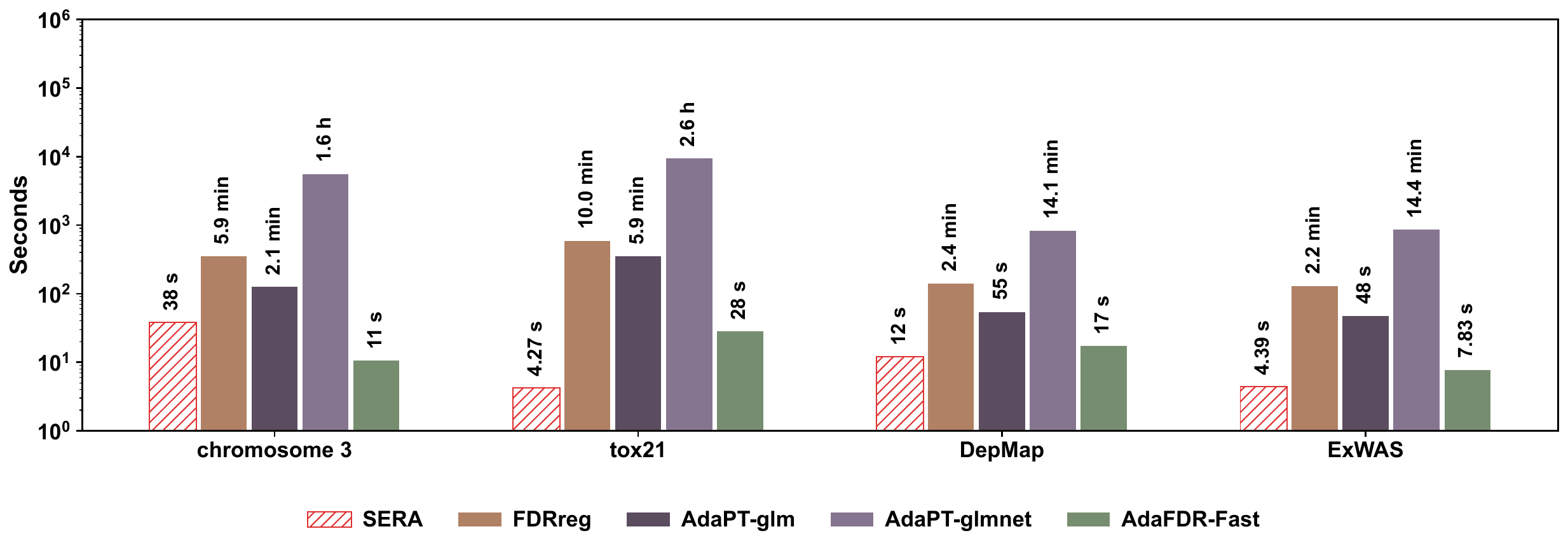}
        \caption{Elapsed time}
        \label{fig:sec5_real_time}
    \end{subfigure}
    \caption{Number of rejections across target FDR levels (a) and elapsed time on a log scale (b) in the four applications.}
    \label{fig:sec5_real_rejections}
\end{figure}

On chromosome~3, SERA and AdaPT-glm make several times more rejections than BH and the $p$-only procedure, and SERA makes the most rejections at the smaller target levels (Figure~\ref{fig:sec5_real_rejections}, Table~\ref{tab:sec5_real_summary}). On ExWAS, the covariate-adaptive methods perform similarly and exceed BH at the larger target levels. On DepMap and Tox21, SERA stays close to the $p$-only procedure, and the AdaPT variants make somewhat more rejections at several levels. SERA completes in less time than the AdaPT variants on every dataset (Figure~\ref{fig:sec5_real_time}).

\begin{table}[h!]
    \centering
    \footnotesize
    \caption{Rejections in the four applications. AdaPT uses ten refits. In each row, the largest count among BH, SERA, and the AdaPT variants is underlined in bold, and the second largest is in bold.}
    \label{tab:sec5_real_summary}
    \begin{tabular}{llccccc}
        \toprule
        Data & $\alpha$ & BH & $p$-only & SERA & AdaPT-glm & AdaPT-glmnet \\
        \midrule
        \multirow{3}{*}{Chromosome 3}
            & 0.05 & 49 & 68 & \textbf{\underline{425}} & \textbf{242} & 242 \\
            & 0.10 & 57 & 125 & \textbf{\underline{944}} & \textbf{907} & 842 \\
            & 0.20 & 193 & 623 & \textbf{\underline{1910}} & \textbf{1819} & 1540 \\
        \midrule
        \multirow{3}{*}{ExWAS}
            & 0.05 & 464 & 462 & \textbf{469} & 460 & \textbf{\underline{480}} \\
            & 0.10 & 646 & 655 & \textbf{\underline{773}} & \textbf{760} & 751 \\
            & 0.20 & 1040 & 1175 & 1207 & \textbf{\underline{1255}} & \textbf{1210} \\
        \midrule
        \multirow{3}{*}{DepMap}
            & 0.05 & 1368 & 1838 & 1852 & \textbf{\underline{1951}} & \textbf{1865} \\
            & 0.10 & 2119 & 3080 & 2881 & \textbf{\underline{3000}} & \textbf{2976} \\
            & 0.20 & 3455 & 4941 & 4790 & \textbf{4910} & \textbf{\underline{4958}} \\
        \midrule
        \multirow{3}{*}{Tox21}
            & 0.05 & 1409 & 1719 & 1685 & \textbf{\underline{1869}} & \textbf{1796} \\
            & 0.10 & 1766 & 2221 & \textbf{2274} & 2273 & \textbf{\underline{2292}} \\
            & 0.20 & 2359 & 3045 & \textbf{3107} & 3037 & \textbf{\underline{3130}} \\
        \bottomrule
    \end{tabular}
\end{table}

Table~\ref{tab:sec5_real_covariates} lists the selected covariates. The gain over the $p$-only procedure follows the size of the fitted adjustment. The covariates selected on chromosome~3 change the posterior odds by the largest factors, whereas those selected for DepMap and Tox21 change them by factors between about $0.5$ and $2.4$, and SERA's rejections there stay close to the $p$-only procedure. On chromosome~3, the indicator and log-magnitude terms of the intronic annotation enter with opposite signs, so the presence of the annotation and its magnitude contribute differently to the evidence. In DepMap, lower LOEUF, which indicates stronger constraint against loss-of-function variation~\citep{Karczewski2020}, raises the evidence. In ExWAS, aorta expression raises the evidence given coding-sequence length. The coefficients describe conditional contributions to the fitted evidence score.

\begin{table}[h!]
    \centering
    \footnotesize
    \caption{Selected covariates. Covariates marked with $\dagger$ are prior covariates kept in every support. The odds ratio is the factor by which the fitted posterior odds change as the covariate moves from its 10th to its 90th percentile at $p=10^{-3}$ (Section~\ref{sec4_sparse_adjustment}). Coefficients refer to standardized covariates, and a dash marks a term absent from the selected specification.}
    \label{tab:sec5_real_covariates}
    \begin{tabular}{lcccl}
        \toprule
        Covariate & $\widehat\beta_j$ & $\widehat\gamma_j$ & Odds ratio & Description \\
        \midrule
        \multicolumn{5}{l}{\textit{Chromosome 3} ($m=71{,}994$, $d=16$)} \\
        \texttt{MAF}$^\dagger$                & 1.873    & 0.087    & 33.82                & minor-allele frequency \\
        \texttt{Intron (indicator)}             & $-5.266$ & 0.094    & $7.00\times10^{-6}$ & presence of annotation \\
        \texttt{Intron (log)}         & 4.779    & $-0.171$ & $5.70\times10^{5}$  & magnitude when present \\
        \midrule
        \multicolumn{5}{l}{\textit{ExWAS} ($m=17{,}604$, $d=37$)} \\
        \texttt{log CDS length}$^\dagger$     & 0.454    & --       & 3.16 & coding-sequence length \\
        \texttt{Artery -- Aorta}               & 0.343    & --       & 2.12 & tissue expression \\
        \texttt{Bladder}                       & 0.246    & --       & 1.69 & tissue expression \\
        \texttt{Colon -- Sigmoid}              & 0.101    & --       & 1.24 & tissue expression \\
        \texttt{Esophagus -- Muscularis}       & $-0.084$ & --       & 0.83 & tissue expression \\
        \midrule
        \multicolumn{5}{l}{\textit{DepMap} ($m=16{,}767$, $d=37$)} \\
        \texttt{LOEUF}                         & $-0.386$ & 0.015    & 0.53 & loss-of-function constraint \\
        \texttt{Mean expression}               & 0.291    & $-0.005$ & 2.35 & mean tissue expression \\
        \texttt{Breast -- Mammary Tissue}      & 0.068    & $-0.010$ & 1.34 & tissue expression \\
        \midrule
        \multicolumn{5}{l}{\textit{Tox21} ($m=7{,}912$, $d=152$)} \\
        \texttt{AvgIpc}                        & 0.243    & --       & 1.82 & graph information content \\
        \texttt{FpDensityMorgan1}              & $-0.302$ & --       & 0.47 & fingerprint density \\
        \texttt{Chi4v}                         & 0.271    & --       & 1.69 & valence connectivity index \\
        \texttt{NumAromaticRings}              & 0.267    & --       & 1.64 & number of aromatic rings \\
        \texttt{SMR\_VSA10}                    & 0.230    & --       & 1.66 & molar refractivity, VSA bin \\
        \texttt{SlogP\_VSA8}                   & 0.141    & --       & 1.31 & lipophilicity, VSA bin \\
        \texttt{MolWt}                         & $-0.120$ & --       & 0.78 & molecular weight \\
        \texttt{fr\_bicyclic}                  & 0.095    & --       & 1.15 & bicyclic fragment count \\
        \bottomrule
    \end{tabular}
\end{table}

\section{Discussion}
\label{sec:discussion}

SERA represents covariate-adaptive evidence as a $p$-value reference plus a sparse covariate adjustment, learns this adjustment once from folded $p$-values, and calibrates the resulting fixed ordering with Selective SeqStep+. The selected covariates therefore describe the final rejection rule directly, and the procedure requires a single model fit.

\paragraph{Limitations.}
The selected support and coefficients describe the fitted adjustment and its contribution to the evidence score, which Section~\ref{sec3_strength_evidence} expresses relative to the evidence carried by the $p$-value alone. They are conditional contributions to this score rather than standalone tests or causal effects of the covariates. The FDR guarantee rests on conditional mirror-conservatism and conditional independence of the null $p$-values, and it holds for any working model, whose fit affects the ordering and hence power. Because mirror-based calibration compares the two tails of the $p$-value distribution, applying it in practice also requires both tails to be recorded at comparable resolution.

\paragraph{Future work.}
Extending the calibration to dependent nulls, such as variants in linkage disequilibrium or co-regulated genes, would broaden the range of applications. Generalized masking functions~\citep{chao2021adaptgmm} offer a further extension. If the mirror region is placed away from $p=1$, null $p$-values concentrated near one no longer inflate the estimated false discovery proportion, and smaller rejection sets become attainable. Selection frequencies under resampling and permutation of individual covariates would quantify the stability and informativeness of the selected covariates, and for strongly correlated covariates, such as tissue expression profiles or molecular descriptors, these summaries can be reported for groups of interchangeable covariates. Finally, a researcher's prior ranking of the hypotheses can enter the score in the same way as minor-allele frequency in the chromosome~3 application, as a covariate kept in every candidate support.

\bibliographystyle{plainnat}
\bibliography{refs}

\newpage

\appendix

\section{Beta-family working model}
\label{app_beta_family}

In our experiments, the reference alternative density is $f_1(p;a)=a\,p^{a-1}$ with $0<a<1$, that is, $\operatorname{Beta}(a,1)$ with the second shape parameter fixed at one. The reference parameters are $\psi_0=(\pi_0,a)$, and the folded density \eqref{eq:sec4_reference_folded_density} becomes
\begin{equation}
    q_0(u;\pi_0,a)
    =
    2\pi_0
    +
    (1-\pi_0)\,a\left\{u^{a-1}+(1-u)^{a-1}\right\},
    \qquad 0\le u\le\frac12,
    \label{eq:appA_beta_folded_density}
\end{equation}
so that $\widehat{\mathcal E}_0(p)=\operatorname{logit}(1-\widehat\pi_0)+\log\widehat a+(\widehat a-1)\log p$. With the default adjustment \eqref{eq:sec4_default_adjustment}, the fitted evidence is linear in $\log p$ with slope $a_\theta(x)-1$, where $a_\theta(x)=\widehat a+\kappa+k_\gamma(x)$. The normalizer in \eqref{eq:sec4_odds_normalization} has the closed form
\begin{equation}
    A_\theta(x)
    =
    \frac{1-\widehat\pi_0}{\widehat\pi_0}\,
    \widehat a\,
    \frac{e^{g_\beta(x)}}{a_\theta(x)},
    \label{eq:appA_beta_normalizer}
\end{equation}
which is finite when $a_\theta(x)>0$; the parameter space $\Theta$ imposes this restriction. The induced conditional alternative in \eqref{eq:sec4_induced_conditional_model} is $f_{1,\theta}(p\mid x)=a_\theta(x)\,p^{a_\theta(x)-1}$, a $\operatorname{Beta}\{a_\theta(x),1\}$ density, so smaller values of $a_\theta(x)$ correspond to stronger signals. This is consistent with the sign convention for $\gamma_j$ in Section~\ref{sec4_sparse_adjustment}.

\section{Sensitivity of the side score}
\label{app_score_sensitivity}

For the default adjustment with linear components, differentiating \eqref{eq:sec3_side_score} with respect to $x_j$ gives
\begin{equation}
    \frac{\partial\widehat s(m,x)}{\partial x_j}
    =
    \sigma\{\widehat{\mathcal E}(m,x)\}\,(\beta_j+\gamma_j\log m)
    -
    \sigma\{\widehat{\mathcal E}(1-m,x)\}\,\{\beta_j+\gamma_j\log(1-m)\},
    \label{eq:appC_score_derivative}
\end{equation}
where $\sigma(u)=1/(1+e^{-u})$ and $\widehat{\mathcal E}=\widehat{\mathcal E}_0+\Delta_{\widehat\theta}$. The evidence-scale effect \eqref{eq:sec4_coefficient_effect} therefore enters at both members of the masked pair, weighted by the fitted posterior probability of a signal at each member. When both probabilities are close to one, the $\beta_j$ terms nearly cancel and the change in the side score is driven by $\gamma_j\{\log m-\log(1-m)\}$. When the mirror member carries little fitted evidence, the derivative is approximately $\sigma\{\widehat{\mathcal E}(m,x)\}(\beta_j+\gamma_j\log m)$. The size of a coefficient and its influence on the ordering can therefore differ across regions of $(m,x)$, and threshold profiles such as those in Section~\ref{sec5_experiments} display this influence directly.

\section{Real-data details}
\label{app_real_data}

Table~\ref{tab:app_real_data} lists the hypotheses, $p$-values, and covariates in the four applications. ExWAS, DepMap, and Tox21 share a common preprocessing. Hypotheses are matched to their covariates by gene symbol or compound structure, and hypotheses with a missing $p$-value or covariate are removed. Covariates with zero variance are removed. Continuous covariates with heavy right tails are log-transformed or capped at their 99th percentile, and all continuous covariates are then standardized to mean zero and unit variance.

\begin{table}[h!]
    \centering
    \small
    \begin{tabular}{lp{0.40\textwidth}rrp{0.24\textwidth}}
        \toprule
        Data & Hypotheses and $p$-values & $m$ & $d$ & Covariates \\
        \midrule
        Chromosome 3 & Variants on chromosome~3, association tests 
            & 71{,}994 & 16 & Functional annotations~\citep{finucane2015partitioning}, \texttt{MAF}$^\dagger$ \\
        ExWAS & Genes, rare-variant burden tests for standing height under the M3.1 mask~\citep{Backman2021}
            & 17{,}604 & 37 & Gene-level set, log CDS length$^\dagger$ \\
        DepMap & Genes, moderated $t$-tests of CRISPR gene effects between skin and other solid cancer cell lines~\citep{DepMap2024}
            & 16{,}767 & 37 & Gene-level set \\
        Tox21 & Compounds, Spearman tests of concentration--response in the p53 reporter assay~\citep{huang2016tox21}
            & 7{,}912 & 152 & RDKit molecular descriptors~\citep{RDKit2026} \\
        \bottomrule
    \end{tabular}
    \caption{Data in the real-data applications. The gene-level set consists of median expression in 34 GTEx tissues, mean expression, LOEUF, and log coding-sequence length. Covariates marked with $\dagger$ are prior covariates kept in every support.}
    \label{tab:app_real_data}
\end{table}

The chromosome~3 covariates are minor-allele frequency and functional annotations from the baseline model of stratified LD score regression~\citep{finucane2015partitioning}. Most annotations are zero for a large share of variants. Each such annotation $x_j$ enters the adjustment through an indicator $\mathbf 1\{x_j>0\}$ and a positive-part log term $\log(x_j)\,\mathbf 1\{x_j>0\}$, and the two terms form one group in the penalty of Section~\ref{sec4_sparse_adjustment}. The indicator thus separates the presence of an annotation from its magnitude when present (Table~\ref{tab:sec5_real_covariates}). The chromosome~3 $p$-values are kept at the reported precision, including values equal to one, because the calibration in Section~\ref{sec3_fdr_control} compares the two tails of the $p$-value distribution.

ExWAS and DepMap share a gene-level covariate set built from median expression in 34 tissues of GTEx v8~\citep{GTEx2020}, mean expression across these tissues, the loss-of-function constraint metric LOEUF~\citep{Karczewski2020}, and log coding-sequence length. The ExWAS $p$-values come from gene-level burden tests in 454{,}787 UK Biobank exomes, and the M3.1 mask combines predicted loss-of-function variants with missense variants predicted deleterious by several algorithms~\citep{Backman2021}. In DepMap, hematologic and lymphoid cell lines are excluded, and the remaining solid cancer cell lines are split into skin and other lineages. For each gene, a limma moderated $t$-test~\citep{ritchie2015limma} compares Chronos gene-effect scores between the two groups.

The Tox21 $p$-values come from the raw quantitative high-throughput screening data of the p53 reporter assay in HCT-116 cells (\texttt{tox21-p53-bla-p1})~\citep{huang2016tox21}. We use the FRET ratio readout of this $\beta$-lactamase reporter, measured at 15 concentrations and normalized as described by \citet{huang2016qhts}. Replicate curves are pooled by compound structure, and a two-sided Spearman rank-correlation test between concentration and response gives the $p$-value of each compound. Compounds without a valid structure are removed, together with four compounds whose $p$-value equals one. The covariates are two-dimensional RDKit descriptors~\citep{RDKit2026}. After missing and constant descriptors are removed, near-duplicate descriptors with absolute pairwise correlation at least $0.85$ are pruned. The pruning keeps physicochemical descriptors over functional-group and fingerprint counts, and these over topological and surface-area descriptors. Removing one nearly constant descriptor leaves $152$ descriptors.

\end{document}